%% file: main.tex
\documentclass[twocolumn]{aastex631}

\usepackage{amsmath}
\usepackage{amssymb}
\usepackage{graphicx}
\usepackage{booktabs}
\usepackage{hyperref}
\usepackage{etoolbox}
\patchcmd{\endacknowledgments}
  {\vbox{\unvbox\ackbox}}
  {\unvbox\ackbox}
  {\typeout{Acknowledgments patch successful}}
  {\PackageError{ackfix}
    {Failed to patch acknowledgments}
    {Check the aastex631 class version.}}

\usepackage{etoolbox}

\patchcmd{\enddeluxetable}
  {\null}{}{}
  {\PackageWarning{summary}{Failed to patch enddeluxetable}}

\expandafter\patchcmd\csname enddeluxetable*\endcsname
  {\null}{}{}
  {\PackageWarning{summary}{Failed to patch enddeluxetable*}}

\makeatletter
\def\raggedcolumn@sw#1#2{#1}
\makeatother
\AtBeginDocument{\raggedbottom}

\begin{document}


\title{Towards Optimal Source Selection for Shear Measurements}


\author[0009-0008-8019-2925]{Shixin Yang}
\affiliation{
State Key Laboratory of Dark Matter Physics, School of Physics and Astronomy,\\
Shanghai Jiao Tong University, Shanghai 200240, China
}
\affiliation{
Shanghai Key Laboratory for Particle Physics and Cosmology, Shanghai 200240, People’s Republic of China
}

\author[0000-0003-0002-630X]{Jun Zhang}
\affiliation{
State Key Laboratory of Dark Matter Physics, School of Physics and Astronomy,\\
Shanghai Jiao Tong University, Shanghai 200240, China
}
\affiliation{
Shanghai Key Laboratory for Particle Physics and Cosmology, Shanghai 200240, People’s Republic of China
}

\author[0009-0006-2694-6752]{Cong Liu}
\affiliation{
State Key Laboratory of Dark Matter Physics, School of Physics and Astronomy,\\
Shanghai Jiao Tong University, Shanghai 200240, China
}
\affiliation{
Shanghai Key Laboratory for Particle Physics and Cosmology, Shanghai 200240, People’s Republic of China
}

\author[0000-0001-7169-4642]{Jiarui Sun}
\affiliation{
State Key Laboratory of Dark Matter Physics, School of Physics and Astronomy,\\
Shanghai Jiao Tong University, Shanghai 200240, China
}
\affiliation{
Shanghai Key Laboratory for Particle Physics and Cosmology, Shanghai 200240, People’s Republic of China
}
\affiliation{
Tsung-Dao Lee Institute, Shanghai Jiao Tong University, Shanghai 201210, China
}

\author[0009-0000-3649-5365]{Zhenjie Liu}
\affiliation{
State Key Laboratory of Dark Matter Physics, School of Physics and Astronomy,\\
Shanghai Jiao Tong University, Shanghai 200240, China
}
\affiliation{
Shanghai Key Laboratory for Particle Physics and Cosmology, Shanghai 200240, People’s Republic of China
}
\affiliation{
Kavli Institute for the Physics and Mathematics of the Universe (WPI), The University of Tokyo Institutes for Advanced Study (UTIAS), The University of Tokyo, Chiba 277-8583, Japan
}

\author[0009-0008-4214-0999]{Tingfeng Tang}
\affiliation{
State Key Laboratory of Dark Matter Physics, School of Physics and Astronomy,\\
Shanghai Jiao Tong University, Shanghai 200240, China
}
\affiliation{
Shanghai Key Laboratory for Particle Physics and Cosmology, Shanghai 200240, People’s Republic of China
}

\correspondingauthor{Jun Zhang}
\email{betajzhang@sjtu.edu.cn}

\input{sections/abs}
\input{sections/intro}
\input{sections/sec2}
\input{sections/sec3}
\input{sections/sec4}

\input{sections/discuss}
\input{sections/ack}

\bibliographystyle{aasjournal}
\bibliography{references}

\end{document}

%% file: sections/abs.tex

\begin{abstract}

In the past few decades, a central issue in weak lensing is about developing almost unbiased shear estimators to meet the requirement of stage IV galaxy surveys. Although such shear estimators do exist under ideal observational conditions, in practice, systematic biases can easily rise due to various reasons, such as instrumental effects, PSF uncertainties, source detection and selection, etc.    
Recently, it is proposed that using the field distortion signals, one can calibrate the shear bias onsite, i.e., for the sample of source galaxies in use. In such a new paradigm, any intrinsic shear bias is tolerable, and the research focus should shift to finding the optimal source selection to minimize the effective shear recovery uncertainty, to which small and faint sources can contribute significantly. Using the Fourier\_Quad pipeline and the Dark Energy Survey images, we search for the optimal source selection criterion to reach highest effective quality based on the field-distortion (FD) test. 
Our results show that including faint and small sources makes no evident reduction in statistical uncertainty, while produces more significant systematic scatters. 
Despite substantially reducing the sample size, our optimized selection achieves better shear measurement quality in FD tests than more inclusive samples, demonstrating the importance of balancing statistical precision against systematic contaminations.

\end{abstract}


\keywords{
Weak gravitational lensing (1797) ---
Catalogs (205) ---
Sky surveys (1464) ---
Astronomy data reduction (1861) ---
Astronomy data analysis (1858)
}

%% file: sections/intro.tex
\section{Introduction}
\label{sec:intro}

As a gravitational probe of the total matter distribution, weak gravitational lensing provides a powerful tool for mapping dark matter distributions \citep{Bartelmann2001,Jeffrey2021}, constraining cosmological parameters \citep{Kilbinger2015}, and investigating the nature of dark energy \citep{Mandelbaum2018}. Current and up-coming weak-lensing surveys require the multiplicative shear bias to be controlled at the percent or even sub-percent level \citep{FenechConti2017,Li2022,Zuntz2018,LSSTDESC2018,EuclidCollaboration2025}. Meanwhile, the weak-lensing shear signal is intrinsically small, making it sensitive to a series of systematic effects, thus researchers have to carefully evaluate bias from each effects and selections.

Shear biases can be caused by various reasons in different stages of image processing, including (but not limited to) PSF reconstruction, photon noise, cosmic rays and image defects, astrometric calibration, geometrical image boundaries, source detection and selection, etc.. With the development of the Fourier\_Quad (FQ hereafter) pipeline \citep{Zhang2015,GREAT3R}, we find it highly nontrivial to correct for all these effects \citep{Li_2021a,Li_2021b,Wang_2021,Shen_2022,Zhang2022}. Even for a well prepared/calibrated shear catalog, posterior source selection (e.g., photo-z cut or binning) can introduce additional shear bias \citep{Shen_2025}, the correction of which requires onsite calibration \citep{Liu2026SWSE,Liu2026Onsite}. This is fortunately achievable with the aid of the field-distortion signal, which is a natural add-on to the astrophysical signal, and universally exists in most optical systems \citep{Zhang2019}. This fact implies a huge convenience for shear measurement pipelines (such as FQ) working with individual exposures separately, as in this case, the field distortion signals can be unambiguously saved in the catalog for each galaxy image, enabling onsite calibration whenever it is in use afterwards.     

In the current situation, at least for the FQ pipeline, we believe the top priority should not be about developing unbiased shear estimators anymore (given the readiness of onsite calibration). Instead, it is more rewarding to focus on minimizing the effective uncertainty of shear measurement $\sigma/(1+m)$, where $\sigma$ is the statistical uncertainty characterizing the size of the random scatter of the shear estimator, and $m$ is the multiplicative bias quantifying the sensitivity of the shear estimator to the underlying signal.  

In this work, we study the change of $\sigma/(1+m)$ with respect to source selection. One may naively think that the more sources we use, the more accurate shear measurement is. We will show that this is actually not the case: the faint and small sources can cause significant increase of shear uncertainties as they are  more prone to PSF residuals and instrumental effects. Using the five-band images from the Dark Energy Survey (DES) and the FQ pipeline, we look for an optimal cut at the faint and small end of the sources. We introduce $Q_{\rm shear}$, a quality metric combining statistical uncertainty and excess scatter. We then apply two selection strategies, based on the stellar locus and DES stellar classification, both jointly constrained by signal-to-noise-ratio (SNR), and demonstrate improved shear measurement quality despite the reduced sample size.

This paper is organized as follows. In \S\ref{sec:sec2}, we introduce the DES data and our pipeline used for data processing. In \S\ref{sec:sec3}, we establish the criteria for optimal selection, and show our main results across five bands. Finally, we summarize in \S\ref{sec:discussion}, and discuss some related issues.

%% file: sections/sec2.tex
\section{Data \& Pipeline}
\label{sec:sec2}

\subsection{Data Overview}
\label{sec:overview}

Our analysis uses single-exposure images from the DES, a wide-field optical imaging
survey conducted with the Dark Energy Camera (DECam) in five bands ($g$, $r$, $i$, $z$, and $Y$)
\citep{Abbott2021}.
The science images and their associated data-quality (DQ) masks are obtained from the NOIRLab archive%
\footnote{\url{https://astroarchive.noirlab.edu}}, corresponding to the \texttt{ooi\_v1} and
\texttt{ood\_v1} products, respectively. These images have been processed by the NOIRLab DECam Community Pipeline \citep{Valdes2014}, including instrumental corrections and astrometric and photometric calibrations.
For the $griz$ bands, the vast majority of images have an exposure time of 90 s, whereas the Y-band images have shorter exposure times, mostly $45\,\mathrm{s}$. 

To complement the image-based shear measurements, we use the DES Y6 Gold catalog \citep{Bechtol2026} to obtain photometric information, photometric redshifts.
The magnitudes are derived from the Bulge+Disk Fixed (BDF) model, which jointly fits multi-epoch, multi-band observations with a fixed bulge-to-disk size ratio.
Photometric redshifts are taken from \texttt{DNF\_Z}, estimated using the Directional Neighbourhood Fitting (DNF) method \citep{DeVicente2016}.
We also adopt the $\mathrm{EXT\_MASH}$ flag from the DES Y6 Gold catalog, which combines morphological information from multi-epoch measurements, weighted averages of single-epoch measurements, and coadded images. It takes discrete integer values ($0, 1, 2, 3,$ and $4$), where higher values indicate greater confidence that an object is extended, along with a sentinel value of $-9$ for missing or invalid classifications.

\subsection{Fourier\_Quad\ Pipeline}
\label{sec:pipeline}

We perform shear measurements on the DES images using the FQ method
\citep{Zhang2011,Zhang2015,Zhang2017}, which estimates shear from the
quadrupole moments ($G_1,G_2,N,U,V$) of the 2D galaxy power spectrum and enables a
model-independent treatment of PSF effects. Because the Fourier power
spectrum is invariant under spatial translations, the method avoids biases
associated with galaxy centroid determination. 

Building on this method, we have developed an end-to-end shear measurement pipeline that processes single-exposure science images and produces a shear catalog for each exposure. Designed as a self-contained framework, the pipeline automatically performs pixel masking, background estimation, astrometric calibration, source extraction, PSF reconstruction, and ultimately computing the FQ shear estimators without relying on any external software packages. Note that the pixel masks generated with our pipeline are used together with the official ones. On average, the process takes approximately $0.05\,\mathrm{cpu*sec}$ per source. 
Comparing to the pipeline previously applied to the DECaLS images \citep{Zhang2022}, the present implementation incorporates only several minor modifications to improve numerical stability and the overall robustness.

An important feature of processing individual exposures is that the field-distortion (FD) signal can be preserved. 
FD arises from the spatially varying geometric distortion of the instrumental coordinate mapping, and introduces a predictable shear-like deformation across the focal plane. This signal can be independently determined from the astrometric solution of each exposure. Previous work has demonstrated good convergence of the astrometric solutions using polynomial fits up to high orders \citep{Zhang2019,Zhang2022,Liu2025HSC}, enabling a detailed characterization of the FD pattern. A more quantitative assessment of the FD measurement accuracy will be presented in a separate study.

The independently determined FD signal provides a valuable reference for evaluating shear measurements directly from the observational data. By grouping galaxies according to their predicted FD signals and combining the shear estimators within each bin, the contributions from intrinsic galaxy ellipticities and cosmological shear are expected to average toward zero, provided that sufficiently many galaxies sampling independent sky positions are included. The recovered mean shear should therefore follow the corresponding FD signal \citep{Zhang2019}, allowing the measurement biases to be characterized through the linear calibration relation
\begin{equation}
    \hat{g}_{i,j} = (1+m_i) g_{i,j}^{\rm FD}
    + c_i + \epsilon_{i,j},
    \quad i=1,2,\quad j=1,\ldots,N_{\rm FD},
    \label{eq:fd_calibration}
\end{equation}
where $g_{i,j}^{\rm FD}$ is the shear-like distortion predicted from astrometry in the $j$-th FD bin, $\hat{g}_{i,j}$ is the corresponding recovered shear, and $m_i$ and $c_i$ denote the multiplicative and additive shear biases, respectively. The residual $\epsilon_{i,j}$ describes the scatter around the linear calibration relation. This FD-based validation has been applied to several observational datasets, including CFHTLenS \citep{Zhang2019}, DECaLS \citep{Zhang2022}, and HSC \citep{Liu2025HSC}, demonstrating its utility for assessing shear recovery.

Beyond serving as a validation test, FD also offers a means of calibrating shear measurements directly from the samples we use. 
This onsite calibration approach eliminates the need to rely on bias-free measurement, and its effectiveness has been investigated in our previous work \citep{Liu2026SWSE,Liu2026Onsite}. In the present study, we further extend the role of the FD test from shear calibration to the quantitative assessment of shear measurement quality, providing a basis for optimizing source selection.

%% file: sections/sec3.tex
\section{Shear Catalog \& Source Selection}
\label{sec:sec3}

\subsection{Shear Catalog}
\label{sec:catalog}

Applying our FQ pipeline to the DES single-exposure images, we construct shear catalogs in all five bands ($g$, $r$, $i$, $z$, and $Y$), covering approximately $5000\,\mathrm{deg}^2$. 
As shear measurements are performed independently for each exposure, we distinguish between individual detections ($N_{\rm img}$) and unique sources ($N_{\rm src}$). Our shear catalogs contain $(5.06,\,15.0,\,13.6,\,12.6,\,4.78)\times10^8$ individual detections, corresponding to $(1.89,\,5.38,\,4.99,\,4.63,\,2.99)\times10^8$ unique sources in the five bands, respectively. The surface densities of individual detections range from $26.2$ to $80.5\,\mathrm{arcmin}^{-2}$, while those of unique sources range from $10.1$ to $28.8\,\mathrm{arcmin}^{-2}$. Reflecting the inclusion of many faint detections in this large sample, the median per-exposure SNR ranges from $4.90$ in the $Y$ band to $14.4$ in the $g$ band.
Combining the detections across all five bands, our pipeline recovers $96.1\%$ of the objects in the DES Y6 Gold catalog in at least one band, providing a large and diverse source population for investigating the impact of source selection on shear measurement quality. The detailed statistical information is shown in parentheses in Table~\ref{tab:summary}.

\subsection{Source Selection}
\label{sec:selection}

A large source sample is valuable for shear measurements, but the benefit of retaining additional sources depends on the reliability of the shear information they provide. Low-SNR sources are more susceptible to noise and residual systematic effects, motivating an SNR requirement. However, SNR selection alone does not ensure that the retained sources are sufficiently resolved. Cuts on the resolution factor or related measures of galaxy size relative to the PSF are therefore commonly adopted in weak-lensing analyses
\citep{Mandelbaum2005,Mandelbaum2018HSC,Gatti2021}. Although point sources in principle do not contribute to the shear signal in the FQ method \citep{Zhang2015,Zhang2017}, this property does not guarantee insensitivity to point-source contamination under realistic observing conditions. 

We consider two approaches to identifying extended sources. 
The first approach uses the morphological classification flag $\mathrm{EXT\_MASH}$ from the DES Y6 Gold catalog, with larger values indicating greater confidence that a source is extended. In our catalogs, this classification is effectively binary, with only classes 0 and 4 contributing substantially to the source counts. We therefore retain sources with $\mathrm{EXT\_MASH}=4$. However, because this nearly binary cut prevents us from examining how shear measurement quality varies across a continuous range of selection thresholds, we also consider a more flexible approach.

The second approach exploits the stellar locus in the normalized size distribution, $s\equiv D_{\rm src}/D_{\rm PSF}-1$, where $D_{\rm src}=2p\sqrt{N_{1/2}/\pi}$ is the circularized source diameter, $N_{1/2}$ counts source pixels at or above half the observed peak intensity, and $p=0.2628\,\mathrm{arcsec\,pixel^{-1}}$ is the pixel scale.
The local PSF size is characterized by its Gaussian-equivalent FWHM, $D_{\rm PSF}=2\sqrt{2\ln 2}/k_{1/e}$, where $k_{1/e}=\sqrt{A_{1/e}/\pi}$ and $A_{1/e}$ is the area in angular wavenumber space over which the PSF power is at least $1/e$ of its zero-frequency value.

\input{figures/magsize}

Because point-source sizes are governed by the PSF, stars form a tight, distinct stellar locus. To locate it automatically, we construct size histograms ($\Delta s=0.04$) across populated bins of $i$-band magnitude—used uniformly for all images regardless of their observing
band—and identify in each bin $j$ the dominant size peak $s_j^{\rm peak}$ and its concentration $C_j$, defined as the fraction of sources in the peak bin and its two adjacent bins. The most concentrated peak anchors an initial locus position $s_0$; collecting sources around this position ($|s-s_0|<0.10$) from bins with consistent, well-concentrated peaks ($|s_j^{\rm peak}-s_0|\leq 0.05$ and $C_j\geq 0.6$) yields the locus mean $\mu_\star$ and standard deviation $\sigma_\star$, as illustrated in Figure~\ref{fig:magsize}. Extended sources are then selected via
\begin{equation}
    s>s_{\rm cut}=\mu_\star+d_s\sigma_\star,
    \label{eq:stellar-size-threshold}
\end{equation}
where $d_s$ is an adjustable threshold parameter, with larger values
enforcing a stricter selection. Each morphological criterion is applied
jointly with an SNR cut, defining two parallel strategies for selecting
sources suitable for shear measurements.

\input{figures/1x2fd}

Figure~\ref{fig:1x2fd_ds} illustrates the impact of point-source rejection on shear recovery for both selection strategies. The uncertainties in each FD bin are estimated by jackknife resampling over 50 sky regions defined by spherical $k$-means clustering of the selected galaxies' celestial coordinates \citep{MacQueen1967}. Without point-source rejection, the FD measurements exhibit substantial scatter beyond that expected from their estimated uncertainties. This excess scatter is progressively suppressed as $d_s$ is increased to $1.0$ and then to $2.5$. A similarly pronounced reduction is achieved by restricting the sample to $\mathrm{EXT\_MASH}=4$. These results highlight the importance of point-source rejection in controlling excess scatter in shear measurements. 

Morphological selection, however, is not sufficient on its own to ensure high-quality shear recovery. Figure~\ref{fig:1x2fd_ext} compares the FD measurements with and without an SNR cut of $\mathrm{SNR}>20$, while keeping $\mathrm{EXT\_MASH}=4$ fixed. Although the sample without the SNR cut exhibits only a modest increase in scatter around the line of best-fit, its more striking features are a negative multiplicative bias and a pronounced positive additive bias. The former reflects a reduced shear response, which amplifies the measurement uncertainties upon calibration, while the latter indicates a substantial residual systematic offset. 

Meanwhile, the effect of SNR selection on measurement uncertainty is perhaps less intuitive. Starting from the $\mathrm{SNR}>20$ case in the right panel of Figure~\ref{fig:1x2fd_ext}, relaxing the SNR threshold from $20$ to $10$ reduces the mean uncertainty (from jackknife) across FD bins by only $2.7\%$, whereas removing the SNR cut altogether increases it by $29\%$. This non-monotonic behavior demonstrates that the inclusion of increasingly low-SNR sources eventually degrades the precision of individual FD measurement despite the increased sample size. Such behavior may arise not only from measurement noise but also from the greater susceptibility of low-SNR sources to residual systematic effects. 

Taken together, these results suggest that neither source counts nor galaxy purity alone provides an adequate criterion for optimizing source selection. Instead, the quality of shear recovery after linear calibration should be assessed by accounting for both the measurement uncertainties within individual FD bins and the excess scatter around the calibration relation, as well as the shear response. 

To quantify these contributions, we model the residuals $\epsilon_{i,j}$ in Equation~\eqref{eq:fd_calibration} as Gaussian random variables for each shear component $i$,
\begin{equation}
    \epsilon_{i,j}\sim
    \mathcal{N}\!\left(
        0,\,\sigma_{i,j}^2+s_{\rm int}^2
    \right),
\end{equation}
where $\sigma_{i,j}$ denotes the estimated uncertainty of the ensemble shear measurement in the $j$-th FD bin, and $s_{\rm int}$ accounts for the excess scatter that cannot be explained by these uncertainties alone. While $\sigma_{i,j}$ is estimated separately for each FD bin, $s_{\rm int}$ is assumed to be common to all bins for a given sample and shear component. Treating the bin residuals as independent, we jointly estimate $m$, $c$, and $s_{\rm int}$ by maximizing the Gaussian log-likelihood \citep{Hogg2010}.

This decomposition motivates a quality indicator that accounts for both contributions after linear shear calibration. For each shear component, omitting the component index for simplicity, we define
\begin{equation}
    \boxed{
    Q_{\rm shear}\equiv
    \frac{1}{|1+\widehat m|}
    \left[
        \frac{1}{N_{\rm FD}}
        \sum_{j=1}^{N_{\rm FD}}\sigma_j^2
        +\widehat s_{\rm int}^{\,2}
    \right]^{1/2}
    }
    \label{eq:q_shear_definition}
\end{equation}
where hats denote the fitted parameter values. The factor $1/|1+\widehat m|$ converts the uncertainties to the calibrated shear scale, allowing samples with different shear responses to be compared. A smaller $Q_{\rm shear}$ indicates a smaller characteristic uncertainty in the calibrated FD measurements under this model. When the residuals are consistent with the estimated measurement uncertainties, $Q_{\rm shear}$ is dominated by the statistical term. When those uncertainties are insufficient to explain the residual scatter, the fitted $s_{\rm int}$ provides an additional contribution.
By accounting for both contributions and the fitted shear response, $Q_{\rm shear}$ provides an empirical criterion for evaluating the net effect of selection.

\input{figures/qshear}

We now use $Q_{\rm shear}$ to determine the optimal selection thresholds, starting with the $\mathrm{EXT\_MASH}$-based strategy. Since including sources with $\mathrm{EXT\_MASH}<4$ degrades the measurement quality, we fix $\mathrm{EXT\_MASH}=4$ and vary the SNR threshold. Figure~\ref{fig:qshear_2x5} presents the resulting dependence of $Q_{\rm shear}$ on the SNR threshold across all five bands, revealing a pronounced valley-shaped trend in each band. Starting from relatively permissive thresholds, progressively excluding low-SNR sources improves shear measurement quality. As the selection becomes increasingly restrictive, however, the loss of useful shear signal eventually increases the measurement uncertainty, causing $Q_{\rm shear}$ to rise again. The minimum thus identifies an optimal balance between suppressing systematic contamination and retaining useful shear information. The resulting optimal SNR thresholds are $15$ in the $g$, $i$, and $Y$ bands, and $20$ in the $r$ and $z$ bands.  

The stellar-locus-based strategy allows us to further explore how shear measurement quality responds to continuous variations in both the size and SNR thresholds. Figure~\ref{fig:qshear}(a,b) shows the dependence of $Q_{\rm shear}$ on the size threshold $d_s$, while panels (c,d) show its dependence on the SNR threshold under the joint selection. Varying either threshold produces a valley-shaped trend similar to that observed in Figure~\ref{fig:qshear_2x5}, indicating that an intermediate selection threshold is also favored for the stellar-locus-based criterion. The other four bands exhibit trends similar to those of the $r$ band. Interestingly, in contrast to the $\mathrm{EXT\_MASH}$-based strategy, the optimal thresholds are nearly identical across all five bands, at $d_s\simeq2.5$ and $\mathrm{SNR}>15$. We therefore adopt these thresholds jointly for the stellar-locus-based selection.

Both strategies demonstrate that the contribution of additional sources must be judged by their effect on the recovered shear. For the samples examined here, a more restrictive selection can reduce both excess scatter and measurement uncertainty despite retaining fewer sources. The thresholds identified by minimizing $Q_{\rm shear}$ provide the selections used to construct the optimal shear measurements within our FQ framework.

%% file: figures/magsize.tex
\begin{figure}[t]
    \centering

    \includegraphics[width=\columnwidth]{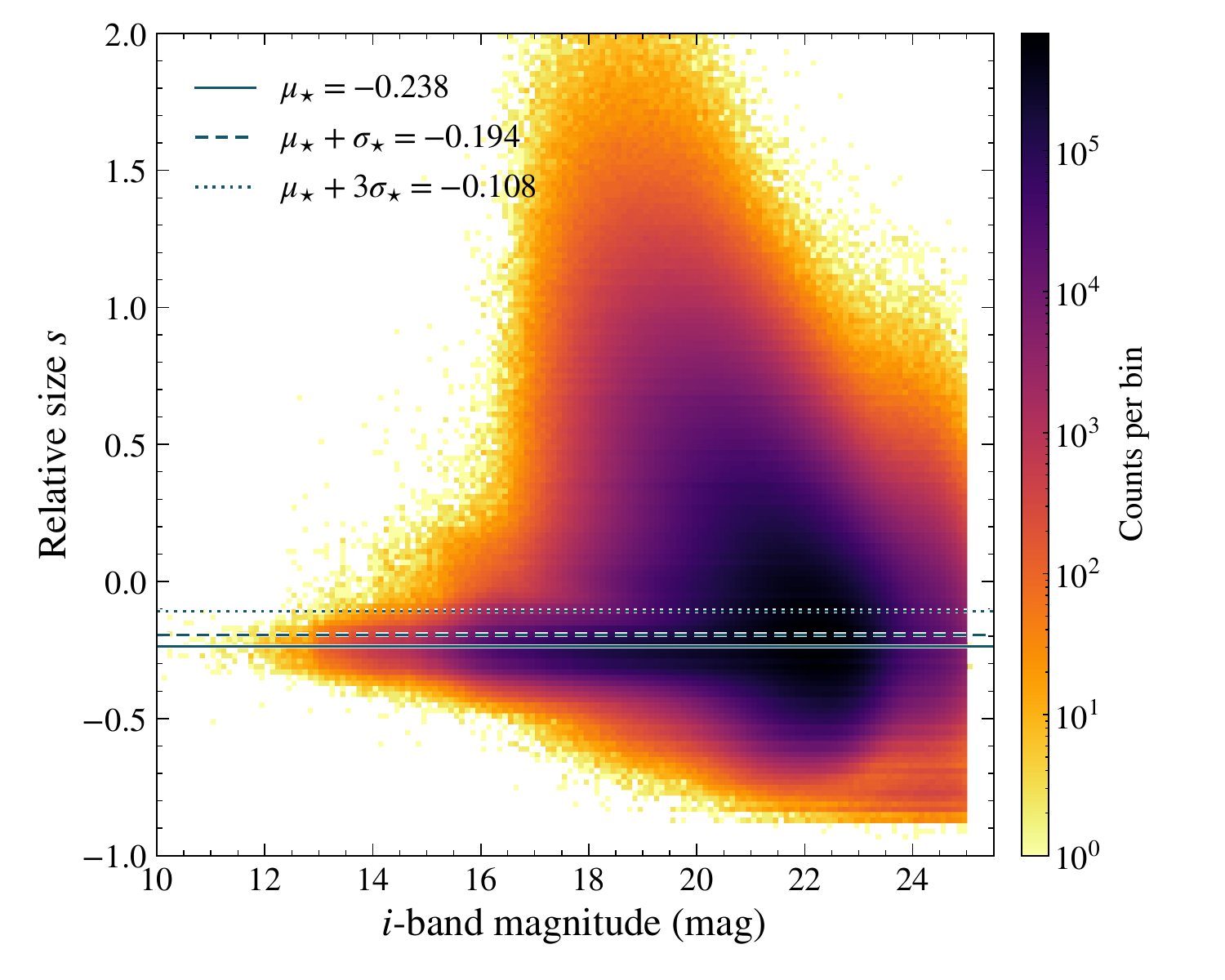}

    \caption{2D distribution of $i$-band magnitude versus the dimensionless size indicator $s$, constructed from DES $r$-band images. The color scale shows the number of detections per bin on a logarithmic scale, with repeated observations of the same source counted separately. The solid line marks the fitted stellar locus $\mu_\star$, while the dashed and dotted lines indicate the $d_s=1$ ($\mu_\star + \sigma_\star$) and $d_s=3$ ($\mu_\star + 3\sigma_\star$) selection thresholds, respectively.}
    \label{fig:magsize}
\end{figure}

%% file: figures/1x2fd.tex
\begin{figure}[t]
    \centering

    \includegraphics[width=0.95\columnwidth]{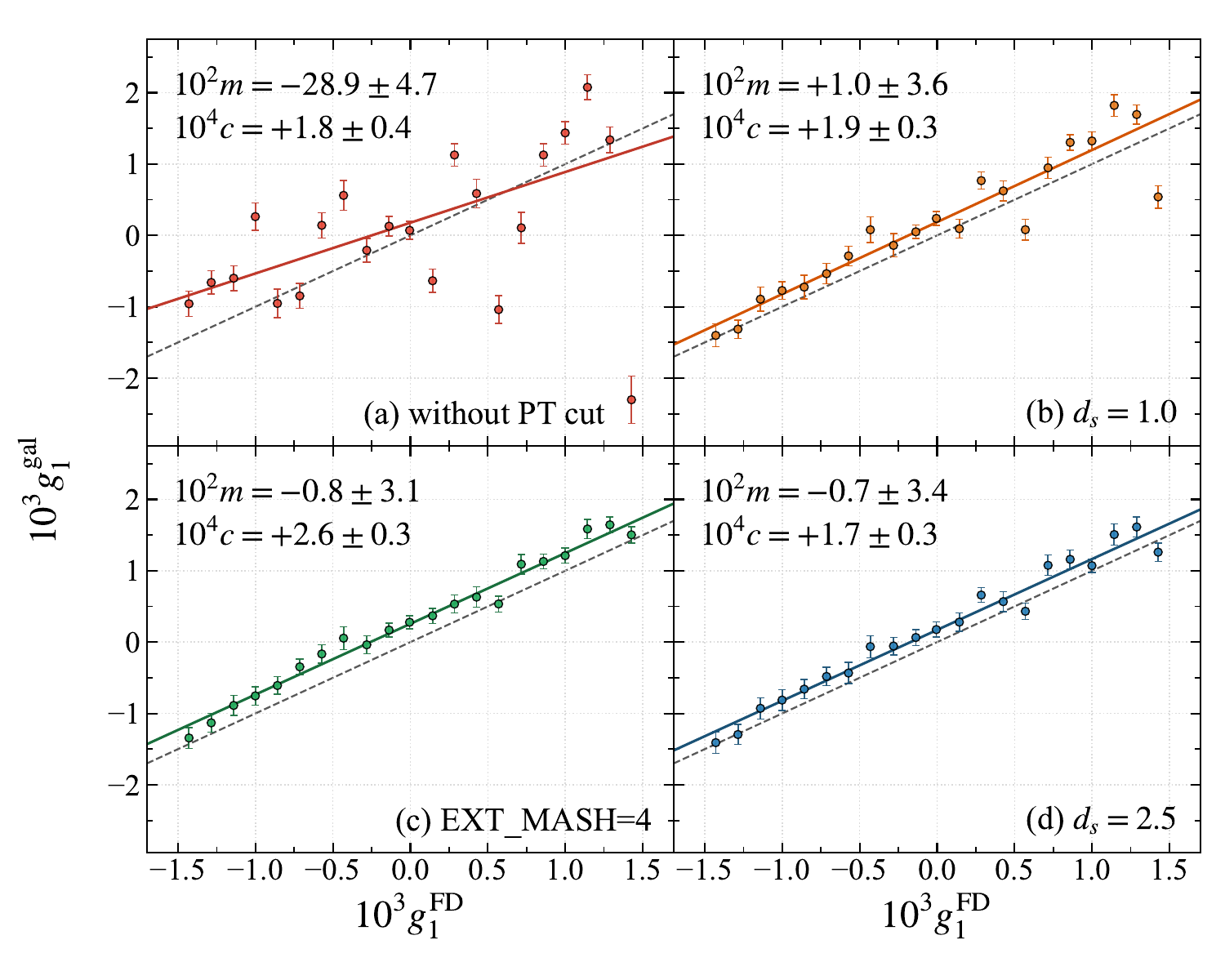}

    \caption{Field-distortion (FD) tests for the $g_1$ shear component in the $r$ band under different point-source rejection criteria: (a) no point-source (PT) cut, (b) $d_s = 1.0$, (c) $\mathrm{EXT\_MASH} = 4$, and (d) $d_s = 2.5$. All samples are subject to $\mathrm{SNR} > 15$. The grey dashed line represents the unbiased relation $g^{\rm gal}=g^{\rm FD}$, while the colored solid lines show the linear fits $g^{\rm gal}=(1+m)g^{\rm FD}+c$.}
    \label{fig:1x2fd_ds}
\end{figure}

\begin{figure}[t]
    \centering

    \includegraphics[width=0.95\columnwidth]{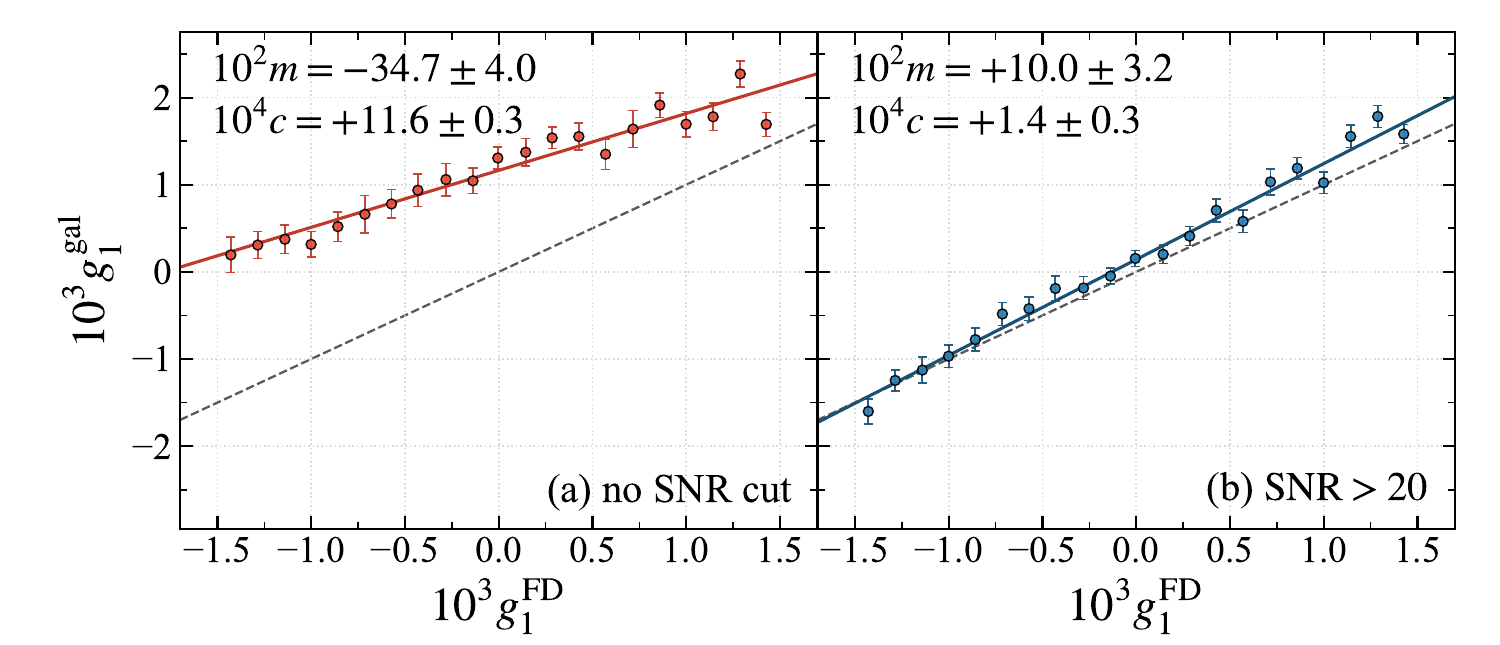}

    \caption{FD tests for the $g_1$ component in the $r$ band, without an SNR cut (left) and with $\mathrm{SNR}>20$ (right), both restricted to $\mathrm{EXT\_MASH}=4$. The line conventions and error estimation follow those in Figure~\ref{fig:1x2fd_ds}.}
    \label{fig:1x2fd_ext}
\end{figure}

%% file: figures/qshear.tex
\begin{figure*}[t]
    \centering

    \includegraphics[width=\textwidth]{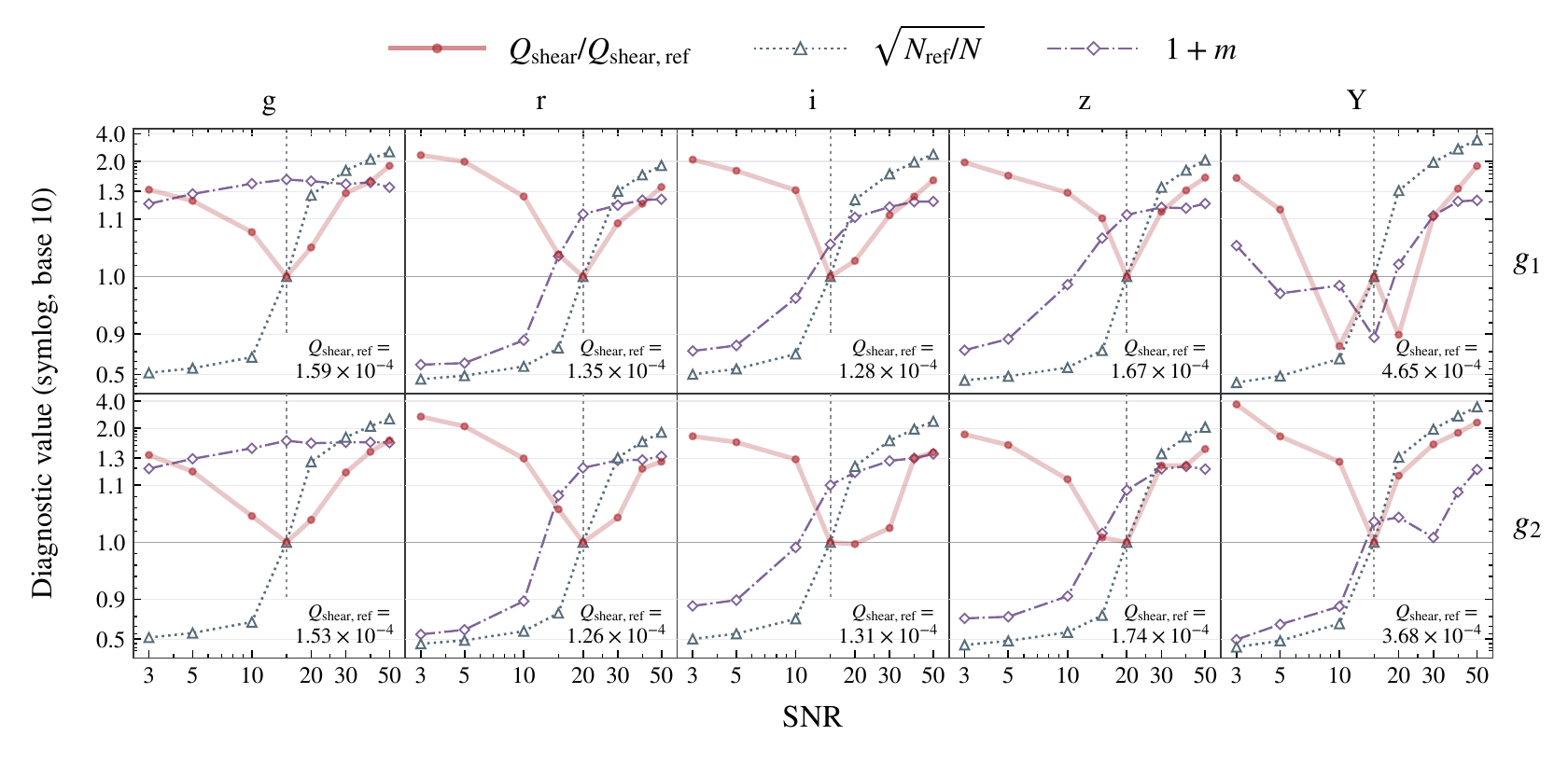}
    
    \caption{Dependence of shear quality $Q_{shear}$ (solid red line) on the SNR threshold under $\mathrm{EXT\_MASH}=4$ across five bands. The dashed gray line with triangular markers represents the square root of the reciprocal of total number of sources; and the purple line with diamond markers represents the multiplicative bias. Note that the $y$-axis uses a shifted symmetric logarithmic (symlog) scale centered at $1$, which is linear within $[0.9, 1.1]$ and base-10 logarithmic outside this range.}
    \label{fig:qshear_2x5}
\end{figure*}

\begin{figure}[t]
    \centering

    \includegraphics[width=\columnwidth]{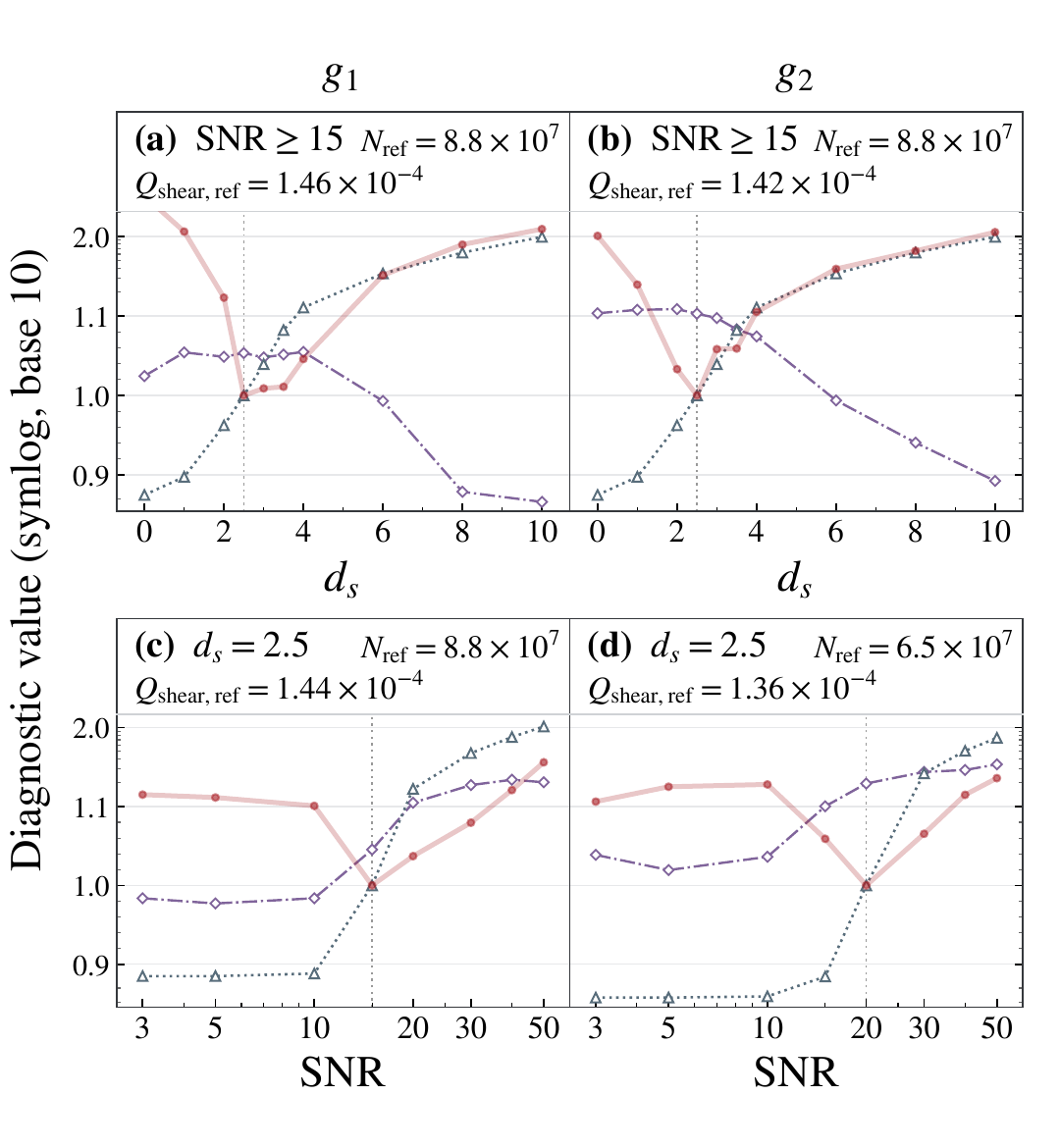}
    
    \caption{Dependence of the shear quality metric $Q_{\rm shear}$ on the selection threshold for the $r$-band data. The left and right columns show results for $g_1$ and $g_2$, respectively, with the top row varying $d_s$ (panels a and b) and the bottom row varying $\mathrm{SNR}$ at a fixed threshold of $d_s = 2.5$ (panels c and d). Line styles, markers, and the $y$-axis scale follow Figure~\ref{fig:qshear_2x5}. Slight differences in $Q_{\rm shear}$ between panels (a) and (c) at the overlapping selection point arise because at most five measurements are randomly sampled per multi-exposure source, introducing minor sample variations across tests.}
    \label{fig:qshear}
\end{figure}

%% file: sections/sec4.tex
\subsection{Properties of the FQ Shear Catalog}
\label{sec:results}

\input{figures/2x5fd}

\input{figures/skycoverage}

Having determined the optimal selection thresholds for both strategies, we now examine the resulting shear measurements across the five DES bands. 
Note that throughout both the preceding optimization tests and the final measurements, we apply a common set of basic quality cuts to remove photometric outliers, exclude measurements with unreliable PSF models, and limit the contribution of repeatedly observed objects.
Specifically, we impose constraints on the number of stars used for PSF interpolation.
Furthermore, because our single-exposure processing yields multiple measurements of the same object, we randomly select at most five measurements per object for the FD test to prevent heavily observed sources from contributing disproportionately.

The final FD tests are presented in Figure~\ref{fig:2x5fd} for the $\mathrm{EXT\_MASH}$-based selection and Figure~\ref{fig:ds_fd} for the stellar-locus-based selection. Both strategies yield relatively small additive and multiplicative shear biases in the $r$, $i$, $z$, and $Y$ bands, whereas substantial biases persist in the $g$ band—most notably a pronounced multiplicative bias $m$ that remains under both strategies, pointing to residual systematic effects beyond what source selection can remove. In terms of overall measurement quality, the $\mathrm{EXT\_MASH}$-based selection yields slightly lower $Q_{\rm shear}$ values in most bands than the stellar-locus-based selection. Given the systematically driven multiplicative bias in the $g$ band and the relatively small sample size in the $Y$ band, we recommend the $\mathrm{EXT\_MASH}$-selected $r$-, $i$-, and $z$-band catalogs for weak-lensing analyses, while the stellar-locus-based criterion remains a viable alternative whenever external star--galaxy classification is unavailable.

\input{tables/summary}

The statistical properties of the shear catalogs, obtained using the optimal combination of $\mathrm{EXT\_MASH}$ and SNR selection, are presented in Table~\ref{tab:summary} alongside those without selection discussed earlier, illustrating the changes in source counts, number densities, and median SNR resulting from the selection.

To estimate the per-galaxy shape noise, we combine the FQ estimators ($G_1, G_2, N, U, V$) of each galaxy across its repeated observations so that each unique galaxy enters the ensemble shear estimation only once. We then determine the total ensemble uncertainty via jackknife resampling and multiply it by $\sqrt{N_{\rm src}}$ to obtain the shape noise. For the combined five-band sample, we obtain $\sigma_{g_1}=0.30$ and $\sigma_{g_2}=0.25$, corresponding to a root-mean-square value of $0.276$ per component, which are comparable in magnitude to the shape noise of $0.261$ and $0.289$ reported for the official DES Y3 and Y6 shear catalogs, respectively \citep{Gatti2021,Yamamoto2025}.
The corresponding estimates for individual bands are also reported in Table~\ref{tab:summary} for the selected samples.

Combining the selected samples across all five bands and retaining objects that pass the selection in at least one band, we obtain the sky distribution shown in Figure~\ref{fig:skycover}, covering an area of $5196\,\mathrm{deg}^2$ with a mean galaxy number density of $4.2\,\mathrm{arcmin}^{-2}$.

Although the resulting galaxy number density is relatively low, it can be increased considerably by relaxing the selection thresholds. For instance, adopting a uniform cut of $\mathrm{SNR}>10$ across all five bands raises the number density to $8.0\,\mathrm{arcmin}^{-2}$, numerically comparable to the effective number density of $8.22\,\mathrm{arcmin}^{-2}$ reported for the official DES Y6 shear catalog \citep{Yamamoto2025}. More importantly, as demonstrated by our FD tests, this increase in galaxy number density comes at the expense of shear measurement quality. The relatively low number density of our final sample is therefore a consequence of optimizing measurement quality rather than maximizing sample size. These results highlight the importance of accounting for residual systematic effects when determining the usable galaxy population for shear measurements.

%% file: figures/2x5fd.tex
\begin{figure*}[t]
    \centering

    \includegraphics[width=\textwidth]{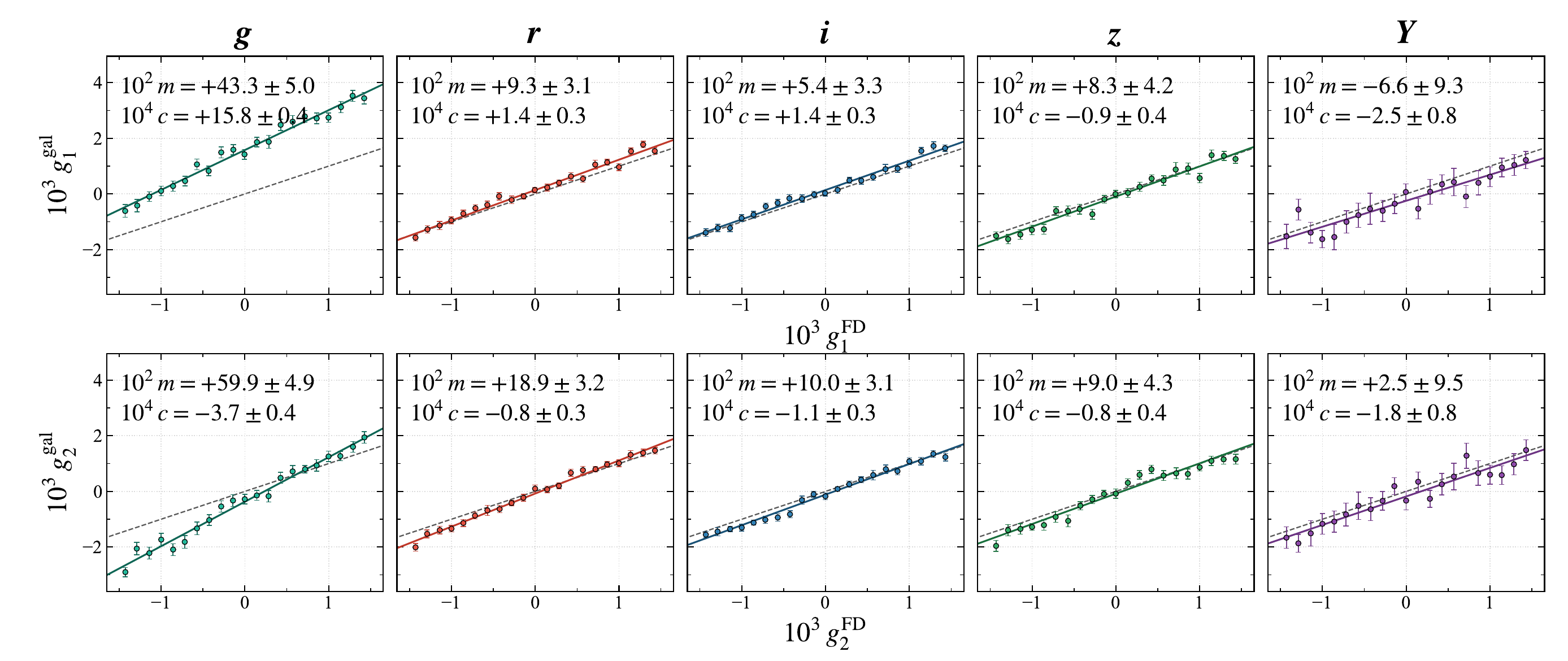}

    \caption{Five bands FD test results under selection $\mathrm{EXT\_MASH=4}$, the $\mathrm{SNR}$ thresholds for each bands are $15/20/15/20/15$, respectively. The meanings of the various lines are consistent with those in Figure~\ref{fig:1x2fd_ds}.}
    \label{fig:2x5fd}
\end{figure*}

\begin{figure*}[t]
    \centering

    \includegraphics[width=\textwidth]{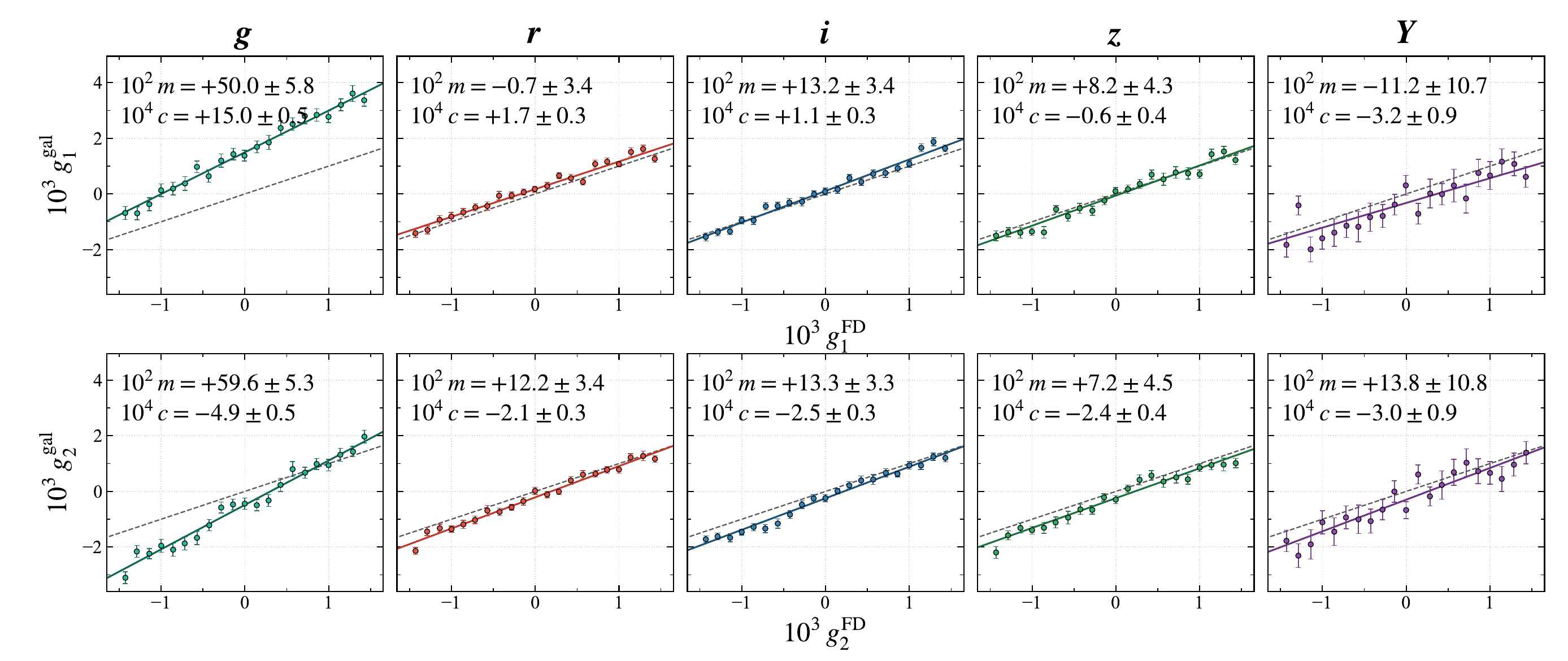}

    \caption{Five bands FD test results under selection $\mathrm{d_s=2.5}$, $\mathrm{SNR}>15$. The meanings of the various lines are consistent with those in Figure~\ref{fig:1x2fd_ds}.}
    \label{fig:ds_fd}
\end{figure*}

%% file: figures/skycoverage.tex
\begin{figure}[t]
    \centering

    \includegraphics[width=\columnwidth]{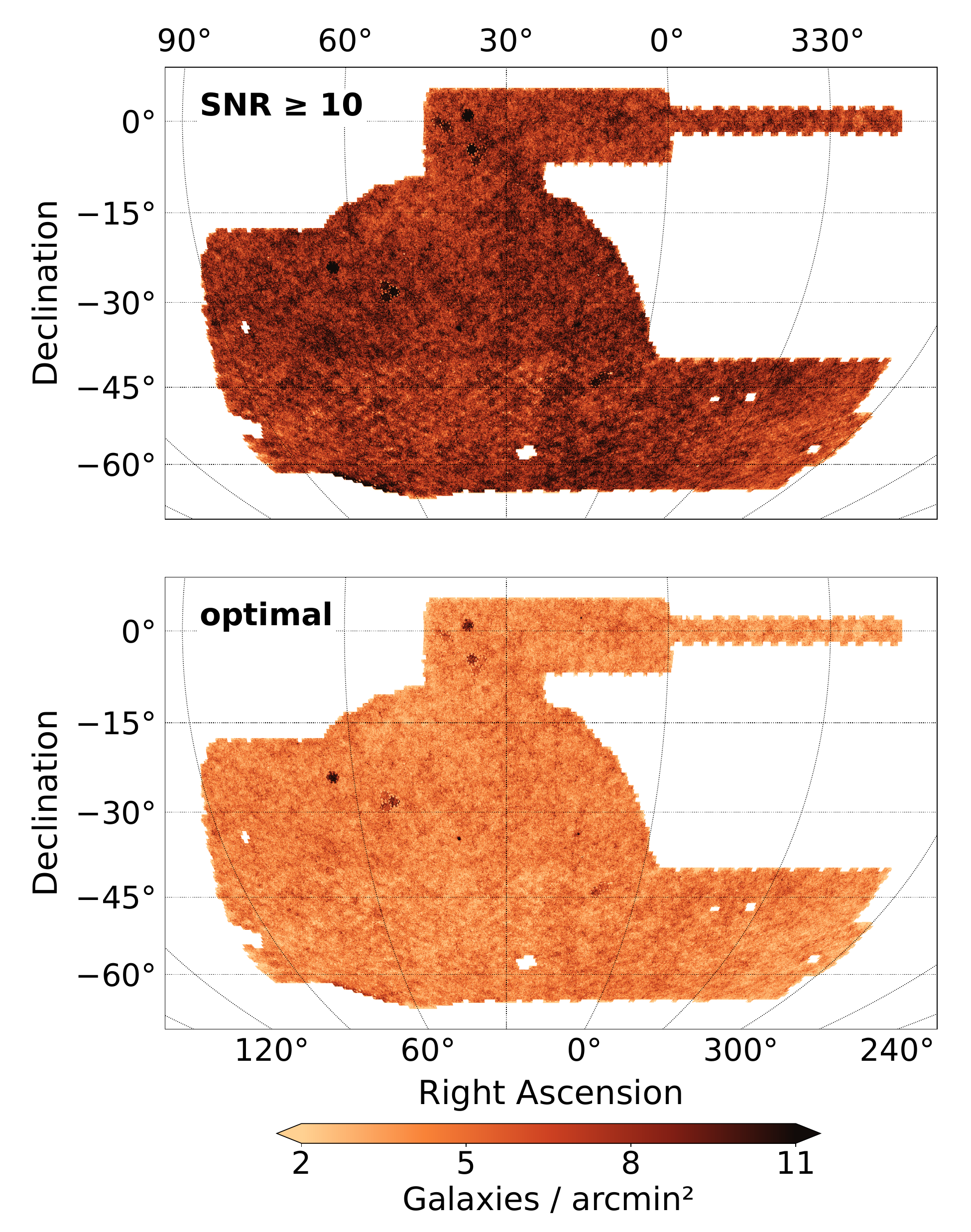}

    \caption{Sky maps of the number density of unique galaxies in the combined $grizY$ sample. The upper panel uses $SNR \ge 10$ in all bands. The lower panel uses the optimal cuts ($SNR \ge 15$ in $giY$ and $SNR \ge 20$ in $rz$).}
    \label{fig:skycover}
\end{figure}

%% file: tables/summary.tex
\begin{deluxetable*}{lccccc}
\tabletypesize{\scriptsize}
\setlength{\tabcolsep}{6pt}
\tablewidth{0pt}
\tablecaption{Summary statistics of the selected and full catalogs
\label{tab:summary}}
\tablehead{
    \colhead{Statistic} &
    \colhead{$g$} &
    \colhead{$r$} &
    \colhead{$i$} &
    \colhead{$z$} &
    \colhead{$Y$}
}
\startdata
\colhead{$N_{\rm img}$ ($10^7$)}
& 7.42 (50.6) & 10.8 (150) & 14.2 (136)
& 5.93 (126) & 1.56 (47.8) \\
\colhead{$N_{\rm src}$ ($10^7$)}
& 3.05 (18.9) & 4.92 (53.8) & 6.80 (49.9)
& 3.08 (46.3) & 1.06 (29.9) \\
\colhead{Area ($\mathrm{deg}^{2}$)}
& 5166 (5190) & 5166 (5190) & 5148 (5183)
& 5131 (5188) & 4552 (5070) \\
\colhead{$n_{\rm img}$ ($\mathrm{arcmin}^{-2}$)}
& 3.99 (27.1) & 5.80 (80.5) & 7.68 (72.7)
& 3.21 (67.4) & 0.952 (26.2) \\
\colhead{$n_{\rm src}$ ($\mathrm{arcmin}^{-2}$)}
& 1.64 (10.1) & 2.64 (28.8) & 3.67 (26.7)
& 1.67 (24.8) & 0.648 (16.4) \\
\colhead{SNR Median}
& 23.9 (14.4) & 33.0 (7.82) & 24.6 (8.53)
& 31.2 (6.97) & 21.6 (4.90) \\
\colhead{$\sigma_{g_1}$}
& 0.30 (-) & 0.20 (-) & 0.28 (-)
& 0.26 (-) & 0.29 (-) \\
\colhead{$\sigma_{g_2}$}
& 0.27 (-) & 0.22 (-) & 0.32 (-)
& 0.25 (-) & 0.29 (-) \\
\enddata
\tablecomments{
Each entry gives the value after selection, followed by the value before selection in parentheses.
$N_{\rm img}$ counts individual detections, including repeated exposures, and $N_{\rm src}$ counts unique sources. $n_{\rm img}$ and $n_{\rm src}$ are the corresponding surface densities. For each unique source, shear estimators from all selected exposures are normalized by the squared flux and summed into a single combined measurement for shape noise estimation.
}
\end{deluxetable*}

%% file: sections/discuss.tex
\section{Conclusion and Discussion}
\label{sec:discussion}

Achieving unbiased shear measurements has long been a central objective of weak gravitational lensing studies, and the control of systematic biases will become increasingly important as future imaging surveys attain higher statistical precision. Source selection must therefore be performed with particular care, as even seemingly innocuous selection criteria may introduce shear biases. The FD test, however, offers a different perspective on this problem. By estimating additive and multiplicative biases directly from the selected observational sample, the onsite calibration approach allows these biases to be corrected without requiring the original measurements to be intrinsically unbiased. 
This opens up greater flexibility in source selection, allowing us to focus on the overall quality of the calibrated shear measurements rather than exclusively on minimizing the biases of the uncalibrated measurements.

We have shown that the inclusion of point-like sources can substantially degrade the quality of shear measurement, highlighting the importance of source selection. 
Motivated by this finding, we investigated two joint source-selection strategies for the DES shear catalogs in five bands ($g$, $r$, $i$, $z$, and $Y$), generated using our FQ pipeline. The two strategies rely on a stellar-locus-based size criterion and the DES morphological classification $\mathrm{EXT\_MASH}$, respectively, both combined with an SNR cut.
To evaluate their performance, we introduced $Q_{\rm shear}$, a quality metric combining the estimated measurement uncertainty and excess scatter after linear shear calibration. Our results show that retaining more sources does
not necessarily improve statistical precision: including additional low-SNR sources can increase the uncertainties of individual FD measurements as well as their scatter around the fitted calibration relation.
Appropriate source selection can therefore improve both aspects of shear recovery, whereas excessively restrictive cuts can degrade precision by removing too many sources that contribute useful shear information. By accounting for both uncertainty contributions and the fitted shear response, minimizing $Q_{\rm shear}$ identifies the selection thresholds that yield the highest measurement quality among those tested.

An interesting outcome of this analysis is that, although the stellar-locus-based selection generally exhibits larger multiplicative biases in the FD tests, its optimal measurement quality is comparable to that achieved with the $\mathrm{EXT\_MASH}$-based selection. This illustrates an important distinction between the magnitude of shear calibration biases and the quality of the calibrated measurements. Within the FQ framework, a selection criterion that introduces a non-negligible multiplicative bias can still be viable, provided that the bias can be reliably calibrated and the resulting measurements retain sufficient statistical precision with limited excess scatter.
Rather than requiring every individual selection criterion to be unbiased \citep{Li_2021a}, one may therefore optimize the selection according to the quality of the calibrated shear measurements. Although the $\mathrm{EXT\_MASH}$-based selection performs slightly better for the present data in most bands, there is no a priori reason to expect that a morphological classification designed for star--galaxy separation also provides the optimal selection for shear recovery. Exploring alternative selection criteria specifically designed to minimize $Q_{\rm shear}$ is therefore a promising direction for future work.

\input{figures/psfresidual}
\input{figures/respons}

As shown in Figure~\ref{fig:psf_residual}, residual PSF errors exhibit pronounced spatial variations across the DECam focal plane. To understand their impact on shear measurements, we examine the sensitivity of different source samples to PSF modeling errors. Although ideal point sources contribute no shear signal in the FQ method, this property can be compromised by residual PSF errors in actual observations.
Using the $r$ band as an example, Figure~\ref{fig:respons} demonstrates that under the same PSF ellipticity residual $\Delta e_{1,2}$, samples containing point-like sources exhibit substantially larger shear biases than those restricted to extended sources. In the presence of spatially varying PSF residuals, this enhanced sensitivity may lead to different levels of shear contamination among FD bins. While contributions consistent with the linear calibration relation can be absorbed into the fitted multiplicative and additive biases, the remaining deviations contribute to excess scatter. This provides a plausible explanation for the improved measurement quality after point-source removal.

Reducing these PSF residuals, however, is not simply a matter of increasing the order of polynomial interpolation. The pronounced radial oscillations in Figure~\ref{fig:psf_residual} resemble those reported by \citet{Schutt2025}, and may arise from higher-order optical aberrations that are not adequately captured by the adopted interpolation. The PSF size residuals also exhibit concentric structures on several CCDs, reminiscent of the detector ``tree rings'' associated with variations in dopant concentration and the resulting spatial variations in charge transport \citep{Plazas2014}.
Although higher-order interpolation may suppress the radial patterns, the limited number of suitable stars on many CCDs makes such fits impractical without sacrificing a substantial fraction of the usable galaxy sample. We therefore retain third-order polynomial interpolation. Developing more accurate PSF models under limited stellar sampling may help alleviate point-source contamination and allow for less restrictive source selection without compromising shear measurement quality \citep{Alonso2024}.

\input{figures/spectra_3x5}

The residual biases observed in the $g$ band also motivate a closer examination of the systematic effects present in the DES images. As illustrated in the top row of Figure~\ref{fig:patterns}, beyond the expected central quadrupole anisotropy induced by PSF ellipticity, the stacked raw source power spectra ($P_{\mathrm{gal}}$) reveal pronounced anisotropic features. Specifically, we observe vertical stripes at approximately $k_x=0$ and $18$, as well as a horizontal feature near $k_y=0$. These structures may arise from detector and readout effects, including correlated low-frequency ($1/f$) noise \citep{Cancelo2012} and differences between the row and column directions of DECam CCDs \citep{Gruen2015}.

These features are particularly relevant to the FQ method, as anisotropic power can contribute directly to the quadrupole moments used for shear estimation, potentially introducing additive shear biases. Encouragingly, the background noise power spectra (middle row of Figure~\ref{fig:patterns}) capture much of this anisotropy, and the stripe-like structures are substantially suppressed after applying the noise correction (bottom row; \citealt{Zhang2015}). Nevertheless, the $g$ band exhibits the strongest residual anisotropy among the five bands. This is qualitatively consistent with the larger $g_1$ additive bias observed in the $g$-band FD tests (Figures~\ref{fig:2x5fd} and \ref{fig:ds_fd}), although establishing a quantitative connection between the two requires further investigation. These observations suggest that improvements at the image-processing level, in addition to source selection, may be necessary to further enhance shear measurement quality.

Our pipeline requires approximately $0.05\,\mathrm{cpu
*sec}$ per source, demonstrating its advantages on large observational datasets. The \texttt{Fourier\_Quad\_Pipeline} is publicly available under the MIT license on GitHub%
\footnote{\url{https://github.com/Syoong-s/Fourier_Quad_Pipeline}}, with functionally equivalent implementations in Fortran 77 and C++. The shear catalogs generated in this work will be made publicly available%
\footnote{\url{https://gax.sjtu.edu.cn/data.html}}
upon the publication of this work. 

Several aspects of the present work warrant further investigation. An immediate priority is to understand the origin of the substantial shear biases observed in the $g$ band, particularly the multiplicative bias, and to quantify the contributions of the residual systematic effects such as PSF ellipticity and anisotropic spectra structures identified in this work.
Meanwhile, the two selection strategies investigated in this work are by no means exhaustive. Alternative selection criteria specifically designed for shear measurements, rather than conventional star--galaxy separation, may yield further improvements in measurement quality.

Beyond source selection, suppressing systematic residuals offers a direct path to higher measurement quality. While the FQ method can tolerate ideal point sources, our DES analysis demonstrates that point sources amplify systematic residuals such as PSF ellipticity, producing excess scatter beyond the statistical uncertainty.
As noted above, exploring improved PSF reconstruction methods 
is therefore a promising direction for reducing these residuals in a future work (e.g., \cite{Alonso2024}).
Furthermore, extending the present analysis to cosmic shear statistics would help establish the extent to which improvements in shear measurement quality translate into reduced systematic contamination in cosmological observables.

Ultimately, the goal is not simply to maximize the number of galaxies retained in a shear catalog, nor to minimize the calibration biases in isolation, but to extract as much reliable shear information as possible from the available observations. The combination of FD-based calibration and data-driven source-selection optimization explored in this work represents a step toward this goal.

%% file: figures/psfresidual.tex
\begin{figure*}[t]
    \centering

    \includegraphics[width=\textwidth]{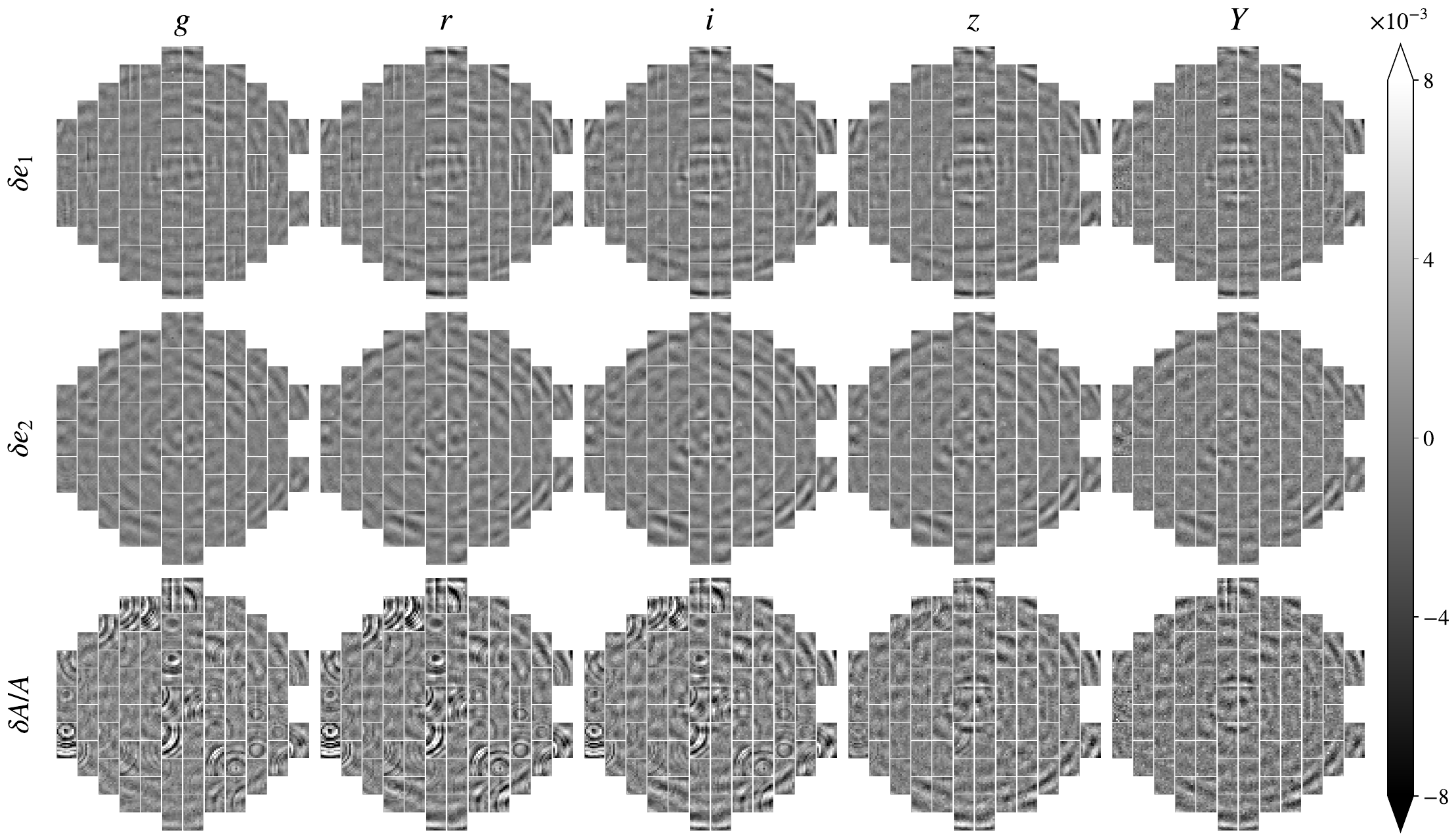}

    \caption{Spatial distribution of PSF residuals across the DECam focal plane in the $g$, $r$, $i$, $z$, and $Y$ bands (columns from left to right). From top to bottom, the rows show the two PSF ellipticity residual components ($\delta e_1$ and $\delta e_2$) and the fractional PSF area residual ($\delta A / A$), respectively.}
    \label{fig:psf_residual}
\end{figure*}

%% file: figures/respons.tex
\begin{figure}[t]
    \centering

    \includegraphics[width=0.95\columnwidth]{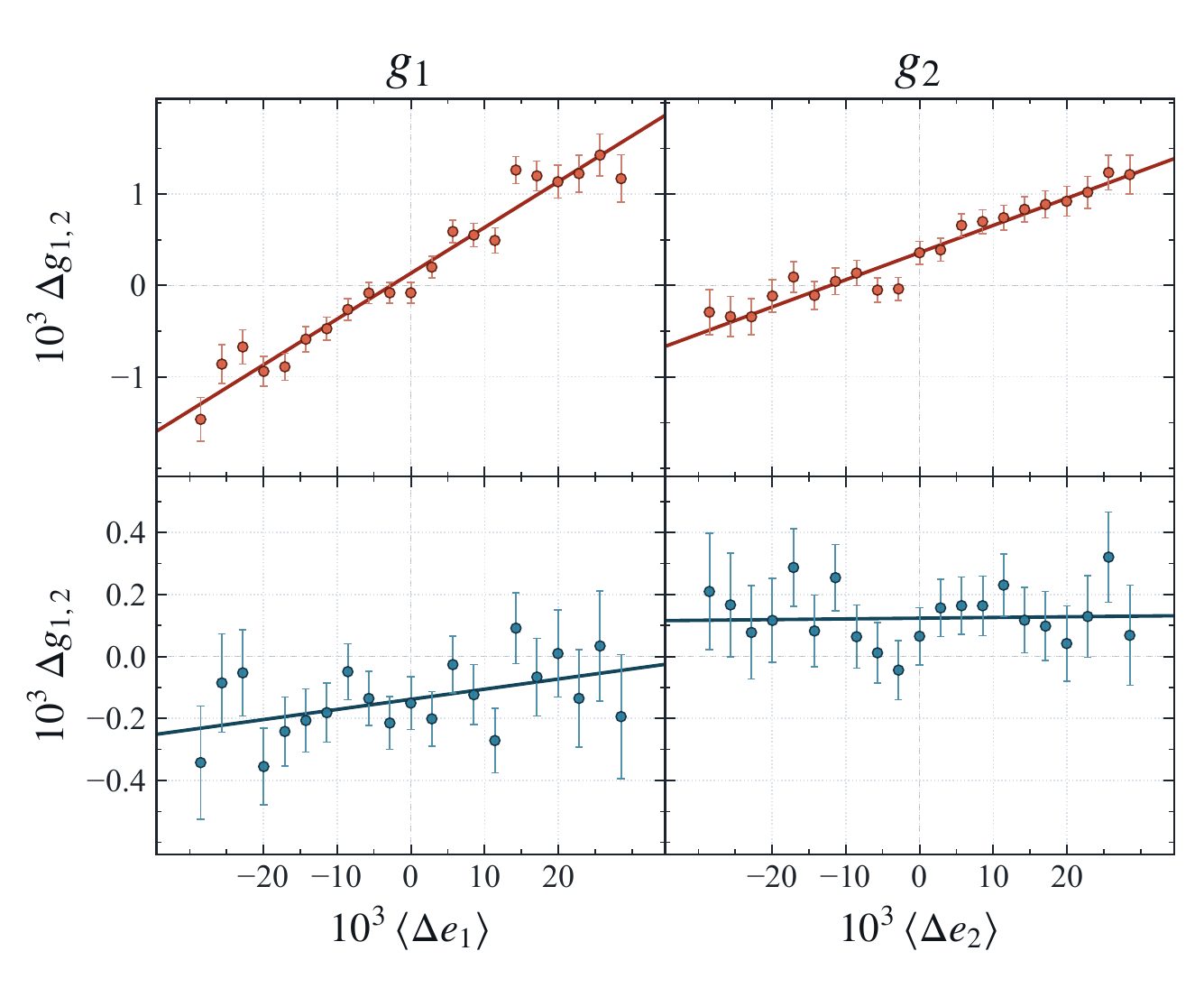}

    \caption{Residual shear bias $\Delta g_{1,2}$ versus PSF ellipticity residual $\langle\Delta e_{1,2}\rangle$ for the $g_1$ (left) and $g_2$ (right) components, using the r-band data. Here $\Delta e_{1,2} = e_{1,2}^{\mathrm{model}} - e_{1,2}^{\mathrm{obs}}$ is the Fourier-space PSF ellipticity residual averaged over stars on each CCD, and $\Delta g_{1,2}$ is the residual shear recovered by PDF-SYM in each $\Delta e_{1,2}$ bin after per-source field-distortion subtraction. Top and bottom rows show the full and galaxy-only ($\mathrm{EXT\_MASH}=4$) samples, respectively. error bars indicate $1\sigma$ uncertainties and solid lines denote linear fits.}
    \label{fig:respons}
\end{figure}

%% file: figures/spectra_3x5.tex
\begin{figure*}[t]
    \centering

    \includegraphics[width=\textwidth]{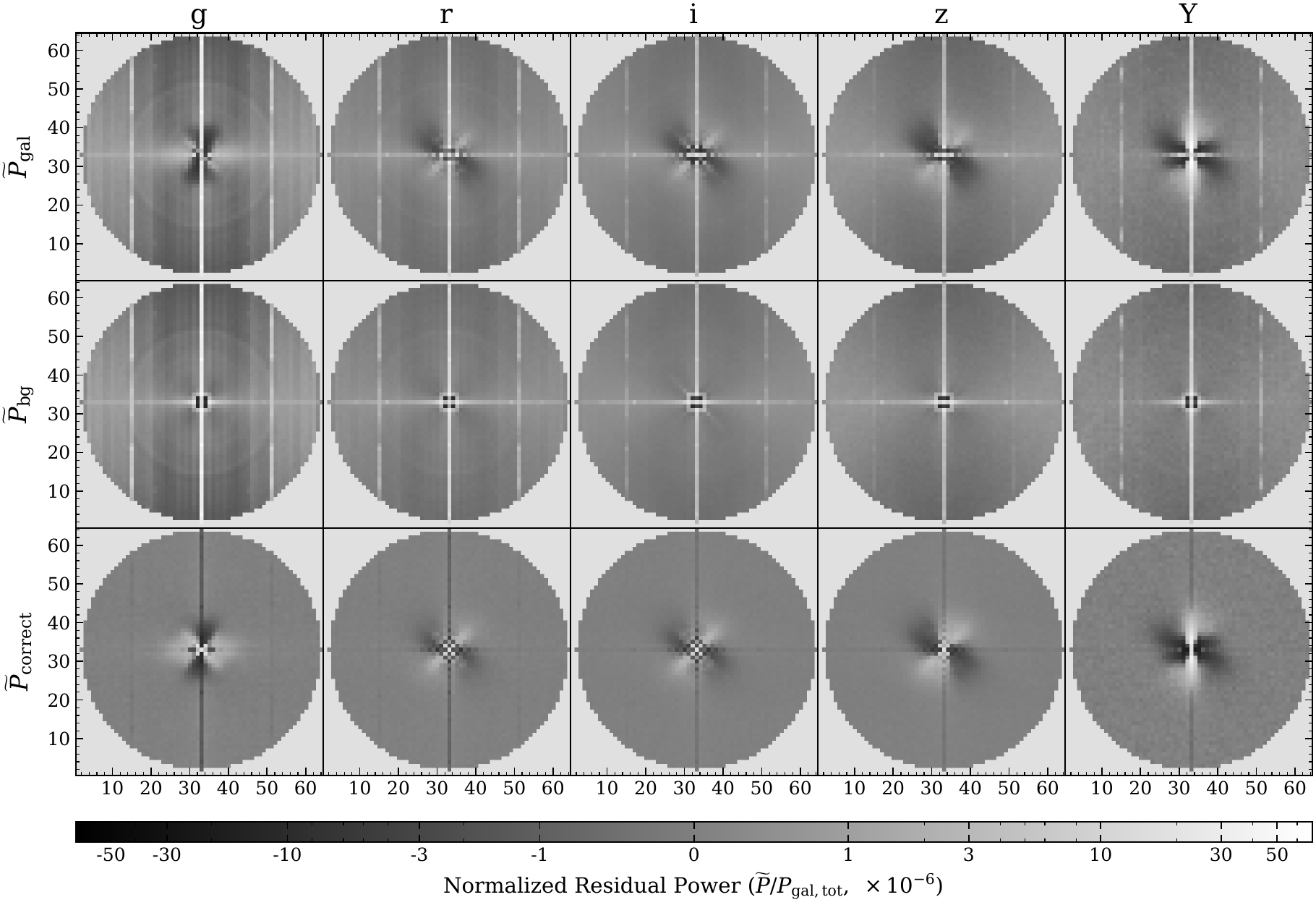}

    \caption{Normalized residual maps ($\widetilde{P}$) of stacked 2D Fourier power spectra across the DES $g, r, i, z, Y$ bands (columns, left to right) for galaxies selected with $10 < \mathrm{SNR} \le 30$ and field-distortion shear $|g_{\mathrm{f}1}|, |g_{\mathrm{f}2}| \le 0.0015$. From top to bottom, rows display the normalized isotropic-subtracted residuals $\widetilde{P}(\mathbf{k}) = [P(\mathbf{k}) - P_{\mathrm{iso}}(r)]/P_{\mathrm{gal,tot}}$ of the raw source ($P_{\mathrm{gal}}$), background noise ($P_{\mathrm{bg}}$), and noise-corrected ($P_{\mathrm{correct}}$) power spectra on $64 \times 64$ Fourier-space pixel grids. Here $r$ is the radial distance (in pixels) from the center at $(33, 33)$, $P_{\mathrm{iso}}(r)$ is a smooth 1D isotropic profile fitted via locally weighted polynomial regression, and $P_{\mathrm{gal,tot}}$ denotes the sum of all pixel values in $P_{\mathrm{gal}}$ for each band. All panels share a symmetric logarithmic (symlog) grayscale that is linear within $[-10^{-6}, 10^{-6}]$ and base-10 logarithmic outside this range. Light gray denotes the masked DC pixel and the region with $r > 31\,\mathrm{pixels}$.}
    \label{fig:patterns}
\end{figure*}

%% file: sections/ack.tex
\begingroup
\let\internallinenumbers\relax

\begin{acknowledgments}

\noindent\textbf{Acknowledgments}
\par\medskip
This work is supported by the National Key Basic Research and Development Program of China (2023YFA1607800, 2023YFA1607802), the NSFC grant (12573004),
and the science research grants from the China Manned Space Project (No. CMS-CSST-2021-A01). The computations presented in this paper were performed on the $\pi$ 2.0 cluster supported by the Center for High Performance Computing at Shanghai Jiao Tong University, and the Gravity supercomputer of the Department of Astronomy at Shanghai Jiao Tong University.
J.S. is supported by T.D. Lee scholarship.

This project used public archival data from the Dark Energy Survey (DES). Funding for the DES Projects has been provided by the U.S. Department of Energy, the U.S. National Science Foundation, the Ministry of Science and Education of Spain, the Science and Technology FacilitiesCouncil of the United Kingdom, the Higher Education Funding Council for England, the National Center for Supercomputing Applications at the University of Illinois at Urbana-Champaign, the Kavli Institute of Cosmological Physics at the University of Chicago, the Center for Cosmology and Astro-Particle Physics at the Ohio State University, the Mitchell Institute for Fundamental Physics and Astronomy at Texas A\&M University, Financiadora de Estudos e Projetos, Funda{\c c}{\~a}o Carlos Chagas Filho de Amparo {\`a} Pesquisa do Estado do Rio de Janeiro, Conselho Nacional de Desenvolvimento Cient{\'i}fico e Tecnol{\'o}gico and the Minist{\'e}rio da Ci{\^e}ncia, Tecnologia e Inova{\c c}{\~a}o, the Deutsche Forschungsgemeinschaft, and the Collaborating Institutions in the Dark Energy Survey.

The Collaborating Institutions are Argonne National Laboratory, the University of California at Santa Cruz, the University of Cambridge, Centro de Investigaciones Energ{\'e}ticas, Medioambientales y Tecnol{\'o}gicas-Madrid, the University of Chicago, University College London, the DES-Brazil Consortium, the University of Edinburgh, the Eidgen{\"o}ssische Technische Hochschule (ETH) Z{\"u}rich,  Fermi National Accelerator Laboratory, the University of Illinois at Urbana-Champaign, the Institut de Ci{\`e}ncies de l'Espai (IEEC/CSIC), the Institut de F{\'i}sica d'Altes Energies, Lawrence Berkeley National Laboratory, the Ludwig-Maximilians Universit{\"a}t M{\"u}nchen and the associated Excellence Cluster Universe, the University of Michigan, the National Optical Astronomy Observatory, the University of Nottingham, The Ohio State University, the OzDES Membership Consortium, the University of Pennsylvania, the University of Portsmouth, SLAC National Accelerator Laboratory, Stanford University, the University of Sussex, and Texas A\&M University.

Based in part on observations at Cerro Tololo Inter-American Observatory, National Optical Astronomy Observatory, which is operated by the Association of Universities for Research in Astronomy (AURA) under a cooperative agreement with the National Science Foundation.

\end{acknowledgments}
\endgroup